\documentclass[11pt,a4paper]{article}
\usepackage{lmodern}
\usepackage[margin=1in]{geometry}
\usepackage{indentfirst}
\usepackage{microtype}
\usepackage{float}

\usepackage{graphicx}
\usepackage{float}
\usepackage[FIGTOPCAP]{subfigure}
\usepackage{booktabs}

\usepackage{amsmath}
\usepackage{amsfonts}
\usepackage{amssymb}
\usepackage{amsthm}

\usepackage[square,comma,numbers,sort&compress]{natbib}

\usepackage{soul}
\usepackage{xcolor}
\usepackage{comment}

\usepackage{authblk}

\usepackage[hidelinks]{hyperref}

\newcommand{\FT}{\mathcal{\mathbf{F}}}

\title{\textbf{Deriving early warning signals for turbulent
thermoacoustic systems using principal component analysis}}

\author[1]{Yue Weng}
\author[1]{Yihong Zhu}
\author[2]{Vishnu R. Unni\textsuperscript{\#}}
\author[3]{R. I. Sujith}
\author[1]{Abhishek Saha\textsuperscript{*}}

\affil[1]{Department of Mechanical and Aerospace Engineering,
University of California San Diego, La Jolla, CA 92093, USA}

\affil[2]{Department of Mechanical and Aerospace Engineering,
Indian Institute of Technology Hyderabad,
Kandi, Sangareddy 502284, India}

\affil[3]{Department of Aerospace Engineering,
Indian Institute of Technology Madras,
Chennai 600036, India}

\date{}

\begin{document}

\maketitle

\begingroup
\renewcommand{\thefootnote}{}
\footnotetext{\textsuperscript{*}Corresponding author:
\texttt{asaha@ucsd.edu}}
\footnotetext{\textsuperscript{\#}Corresponding author:
\texttt{vishnu.runni@mae.iith.ac.in}}
\endgroup

\begin{abstract}

Thermoacoustic instability in turbulent combustion systems can emerge through a gradual transition from broadband combustion noise to large-amplitude periodic oscillations. 
In this study, we developed a Hankel-PCA framework to characterize critical transitions during this process. We embedded measured time series into a higher-dimensional phase space using a Hankel matrix and applied principal component analysis (PCA) to decompose the reconstructed dynamics into energy-ranked modes, enabling us to track individual modal components associated with different dynamics during the transition. 
The framework reveals a systematic reorganization of modal energy during the transition, with energy progressively concentrating in the leading PCA mode pairs. 
Moreover, low-rank reconstruction based on selected mode pairs allows us to isolate distinct frequency bands associated with periodic instability from broadband combustion noise. The reconstructed signals also reveal temporal synchronization between components from pressure and unsteady heat release rate before strong synchronization becomes evident in the original signals. Furthermore, we quantified the geometric flattening of the reconstructed phase space during the transition and identified a consistent scaling relation for the phase-space aspect ratio across multiple experimental datasets. These observations provide multiple potential early-warning indicators of impending instability. Together, these results establish Hankel-PCA as a unified modal framework for identifying dynamical precursors of thermoacoustic instability.

\end{abstract}








\section{\label{sec: intro} Introduction}
In modern combustors such as gas turbines, rocket engines, and industrial burners, combustion takes place in confined geometries at high energy densities.
Under certain operating conditions, unsteady heat release rate (HRR) fluctuations in the reactive flow can couple with the acoustic field, forming a feedback loop.
When this feedback is positive, it can drive the system toward large-amplitude pressure oscillations that disrupt stable operation and may cause hardware damage~\cite{Lieuwen2005book, Oefelein1993jpp, poinsot1987jfm, candel1992Symposium}. 
In recent decades, lean combustion has been widely adopted to reduce emissions in gas turbines and industrial combustion systems \cite{lefebvre2010book, lieuwen2013book}.
However, lean flames are more sensitive to flow perturbations, which makes them more susceptible to thermoacoustic instability. 
As a result, thermoacoustic instability has emerged as a major challenge in the design of modern combustors, motivating extensive efforts toward its prediction, mitigation, and control.

In practical engineering applications, thermoacoustic instability has often been analyzed within linear or quasi-linear acoustic frameworks, such as the flame transfer function and flame describing function \cite{noiray2008jfm}. 
These approaches model the coupling between unsteady heat release rate and acoustics in terms of an input–output response. 
Alternatively, synchronization-based models have been developed to describe the nonlinear interactions between acoustics and unsteady heat release rate, capturing various dynamical transitions in both laminar and turbulent thermoacoustic systems \cite{weng2020nody, weng2023nody}. 
While these modeling approaches provide insights into the coupled dynamics, reliably identifying precursors of instability from experimental time-series measurements under practical operating conditions remains challenging. This difficulty arises from a combination of strong nonlinear feedback, turbulent fluctuations, and limited diagnostic access in real devices.

Usually, the propagation of acoustic waves is considered a linear phenomenon since the amplitude of pressure oscillations is low compared to the mean pressure in the combustor \cite{sujith2020pof}. 
However, the unsteady heat release rate can exhibit strong nonlinearity, as the reactive flow system involves multiple interconnected nonlinear subsystems, such as flame dynamics \cite{matalon2009proc}, hydrodynamic instabilities \cite{fredrich2021pof}, and turbulence \cite{nair2014jfm_multifractality}.  
Nonlinear interactions within these subsystems, along with their coupling to chamber acoustics, can lead to complex dynamics in a thermoacoustic system \cite{suresha2016pre}. 
For instance, in simple laminar setups, such as a Rijke tube with a laminar flame, diverse behaviors like quasi-periodic and chaotic oscillations have been observed \cite{kabiraj2012chaos}, and these states often transition to one another through bifurcations under different control parameters, including flame location \cite{kabiraj2012chaos}, flow rate \cite{wildemans2023cnf}, and flame conditions \cite{liu2023jsv}. 

In addition to the factors discussed above in laminar thermoacoustic systems, the presence of turbulence in practical combustors can further enhance the complexity of the dynamics. 
Typically, the interaction between turbulent flow and flame dynamics introduces broadband pressure fluctuations, known as combustion noise \cite{candel2002proceeding}. 
The broadband fluctuation may ``smear'' the transition near the bifurcation point. 
Additionally, the energy cascade in turbulence can result in dissipation that conceals the development of dominant modes. 
In earlier studies, combustion noise is often approximated as a stochastic fluctuation superimposed on the underlying dynamics \cite{lieuwen2005jpp, noiray2013ijnm}. 
However, the generation of combustion noise in a reactive flow system is fundamentally deterministic rather than stochastic, making it an inherent part of the system's dynamics. 
Recent studies have provided further evidence that combustion noise has a deterministic signature and exhibits characteristics of higher-dimensional chaos \cite{nair2013ijscd, nair2014jfm_multifractality}. 
As the system approaches instability, the amplitude of pressure fluctuations progressively increases, and a dominant frequency emerges from the broadband spectra, which ultimately governs the dynamics as the system enters the regime of periodic oscillation \cite{pawar2017jfm}. 
From this perspective, the transition from combustion noise to instability is a process of self-organization \cite{pavithran2020epl}, during which the system gradually loses its chaotic nature \cite{nair2014jfm_multifractality}. 
Therefore, examining how energy condenses into dominant modes could help identify critical transitions during self-organization and provide early warning signals of impending instability.
Recent studies have revealed a few key transitions as turbulent thermoacoustic systems approach instability, such as changes in synchronization status \cite{pawar2017jfm, moon2020chaos}, intermittency \cite{nair2013ijscd, nair2014jfm_intermittency}, the loss of multifractality \cite{nair2014jfm_multifractality}, power laws linked to self-organizing behaviors \cite{pavithran2020epl, pavithran2020SR}, and the emergence of strange nonchaotic attractors \cite{thonti2024chaos}. 
Nevertheless, existing diagnostic approaches analyze the pressure or heat-release signal as a whole, without explicitly resolving how energy is redistributed among dynamical components during the transition. A modal perspective is therefore useful, since instability emerges through the gradual amplification of organized oscillatory components relative to broadband combustion noise. Hankel embedding combined with Principal Component Analysis (PCA) provides a natural way to reconstruct the phase-space structure and rank these components by energy, allowing the transition to be interpreted as modal energy reorganization rather than only as amplitude growth or spectral narrowing. 

Inspired by the above observations, this study aims to establish a framework for examining geometric changes in the reconstructed phase space in order to provide more detailed information about the energy redistribution during the transition, and capture critical transitions that might be used as early warning signals. 
To investigate how energy redistributes among modes during the transition to instability, we introduce a data-driven modal analysis framework, implemented through phase space reconstruction using a Hankel matrix and PCA for modal decomposition. 
This approach embeds the measured time series into a higher-dimensional phase space and identifies orthogonal modes ranked by their energy content.
By tracking the evolution of these modes, we can quantify how energy condenses from broadband combustion noise into dominant oscillations as the system self-organizes.
The proposed framework is robust to noise, requires no empirical model, and operates using only single-point measurements such as pressure or heat-release signals, making it well suited for turbulent combustor diagnostics. 
The proposed Hankel-PCA framework provides a common modal representation from which we examine three complementary aspects of the transition: modal-energy redistribution, frequency and synchronization behavior of reconstructed modes, and geometric scaling associated with phase-space dimensionality reduction. 
The remainder of this paper is organized as follows. 
Section \ref{sec: exp} describes the experimental dataset, and Section \ref{sec: methods} details the Hankel-PCA methodology. 
Section \ref{sec: modal energy} analyzes the redistribution of modal energy among the PCA modes and relates this transition to geometric changes in the reconstructed phase-space trajectory. 
Section \ref{sec: frequency} examines the frequency content of the PCA modes and identifies the underlying dynamics associated with individual modes. 
Section \ref{sec: low rank and sync} introduces low-rank time-series reconstruction and analyzes hidden synchronization during the transition. 
Finally, Section \ref{sec: power law} presents the derived scaling relation associated with phase-space self-organization.

\section{Experimental details} \label{sec: exp}
\begin{figure}[!ht]
\centering
\includegraphics[width=0.8 \textwidth ]{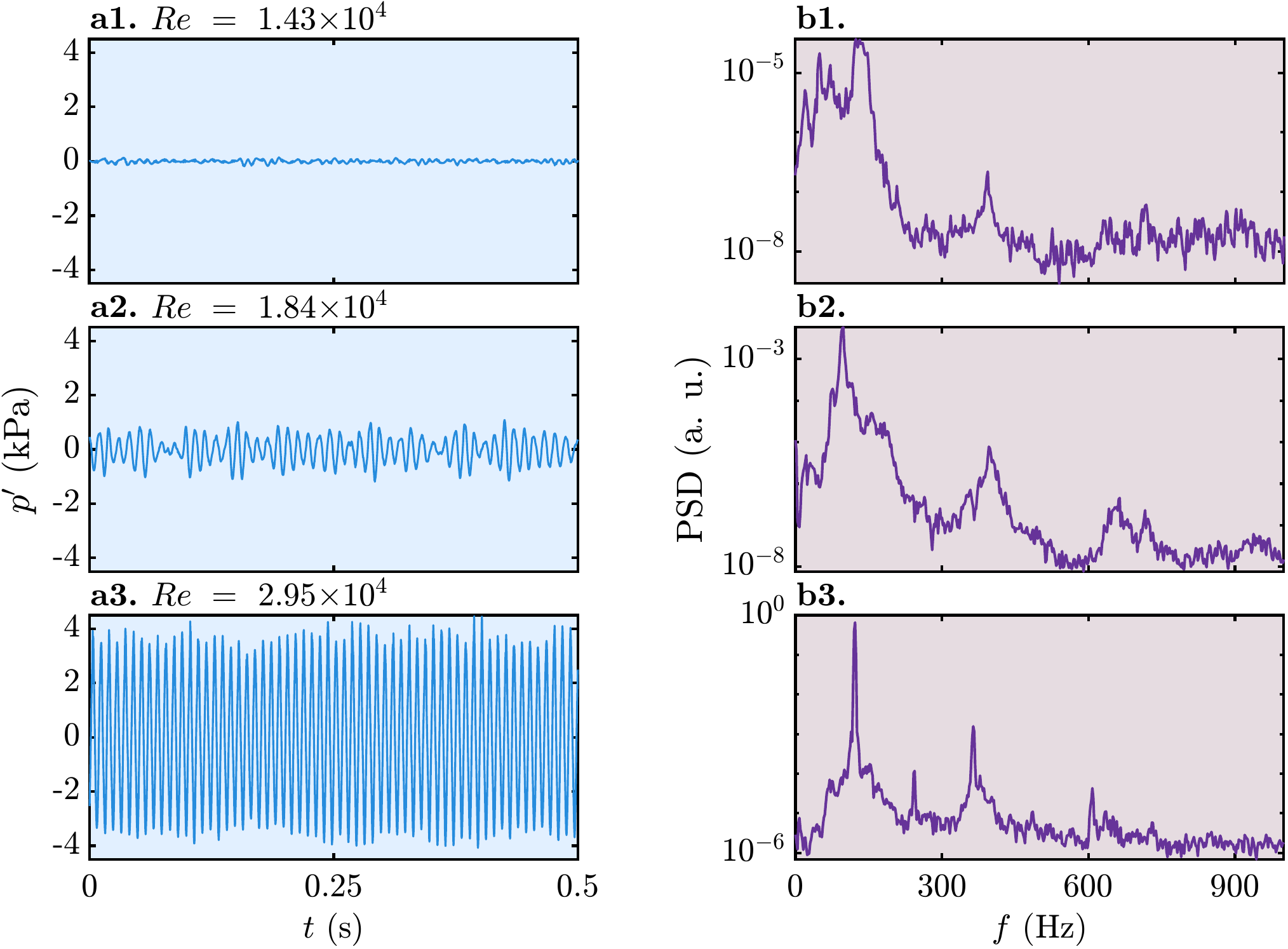}
\caption{Typical dynamics at different $Re$ in the experiment, from top to bottom: Combustion noise, intermittency, periodic oscillation}
\label{fig: fig1_ts_psd}
\end{figure}

In this study, we primarily utilized experimental data from Pawar et al. \cite{pawar2017jfm} to demonstrate the framework. 
The data were obtained from a lab-scale premixed turbulent combustor equipped with a bluff-body flame holder and fueled by liquefied petroleum gas. 
The incoming airflow was premixed with the fuel after passing through a settling chamber before being directed into the combustion section. 
Pressure fluctuations ($p'$) were measured using pressure transducers, while the time series of heat release rate ($\dot q'$) was obtained by measuring the chemiluminescence of $\rm CH^*$ using a photomultiplier tube (PMT). 
The data acquisition for $p'$ and $\dot q'$ was synchronized, with both signals sampled at a frequency of 10 kHz. 
For the operating conditions analyzed here, the Reynolds number ($Re$) 
ranged from $1.43\times10^4$ to $2.95\times10^4$. 
At low Reynolds numbers, the combustor operated stably, with $p'$ exhibiting low-amplitude aperiodic oscillations due to the turbulent environment within the chamber, and the power spectrum exhibited a broadband profile, as shown in Fig.~\ref{fig: fig1_ts_psd}(\textbf{a1}, \textbf{b1}). 
As $Re$ increased, the amplitude of pressure oscillations gradually grew, and bursts of periodic oscillations began to emerge sporadically among the low-amplitude aperiodic oscillations, known as the state of intermittency as shown in Fig.~\ref{fig: fig1_ts_psd}(\textbf{a2}). 
With further increases in $Re$, the system exhibited periodic oscillations characterized by a single dominant frequency, as shown in Fig.~\ref{fig: fig1_ts_psd}(\textbf{a3}, \textbf{b3}).

\section{Methods} \label{sec: methods} 
The primary objective of this study is to develop a framework for identifying critical transitions in the reconstructed phase space and providing early-warning indicators of thermoacoustic instability using only time-series measurements. 
According to Takens' theorem~\cite{Takens1981Dynamical}, one can reconstruct a topologically equivalent phase space by introducing a delayed coordinate system. 
In many studies, phase space reconstruction aims to find an optimized delayed coordinate system that captures the system's dynamics with the minimum number of dimensions. This process involves determining two key parameters: the optimal time lag $\tau$ for the given time series and the minimum embedding dimension $d$. Previous research on thermoacoustic instability~\cite{kabiraj2012chaos, Gotoda2011Chaos, guan2019JFM} has often employed methods like average mutual information (AMI) and False Nearest Neighbor (FNN) to determine these parameters. 
However, as mentioned in the introduction, the low amplitude of signals and unavoidable measurement noise can make it challenging to accurately determine the optimal $\tau$ and $d$. It is important to note, however, that according to Takens' theorem, it is not strictly necessary to use the minimum embedding dimension for phase space reconstruction. Theoretically, the phase space can be reconstructed with more dimensions using an appropriately chosen time lag. 
To address these challenges, we use the sampling time scale as the time lag and employ a large number of dimensions for phase space reconstruction. This approach avoids the need to compute the embedding dimension and optimal time lag~\cite{Gibson1992PhysicaD}, particularly in the context of combustion noise. 
The resulting delay-coordinate representation can be written in Hankel form, where each column contains a time-shifted segment of the measured signal. This representation encodes temporal correlations among delayed coordinates and enables PCA to later extract the dominant low-dimensional structures of the reconstructed dynamics~\cite{Ye2015PNAS, frame2023Plos}.
In this study, we construct the Hankel matrix by placing delayed vectors side-by-side as follows. 

\begin{equation}\label{eqn:hankel}
\mathbf{H}=\left[\begin{array}{ccccc}
x_1 & x_2 & x_3 & \cdots & x_m \\
x_2 & x_3 & x_4 & \cdots & x_{m+1} \\
x_3 & x_4 & x_5 & \cdots & x_{m+2} \\
 \vdots & \vdots & \vdots & \ddots & \vdots \\
x_n & x_{n+1} & x_{n+2} & \cdots & x_{n+m-1}
\end{array}\right]
\end{equation} 
Each column of the Hankel matrix represents a time series shifted by a single time step, and thus, the columns are not independent of one another~\cite{frame2023Plos}. Therefore, it is essential to include a sufficient number of columns to ensure that the minimum embedding phase space is fully contained within the Hankel matrix.
Based on a sensitivity analysis of our dataset, we determined that using 200 columns in the Hankel matrix provides a valid reconstruction of the phase space.
Notably, this number of columns is significantly larger than the product of the time lag $\tau$ determined by AMI and the minimum embedding dimension $d$ obtained from the FNN method. 
This ensures that the reconstructed phase space with the minimum required embedding dimension is a subspace of the Hankel matrix.

The Hankel embedding provides a high-dimensional representation of the reconstructed dynamics, but not all directions contribute equally. To identify the dominant directions of variation, we apply PCA to the mean-centered Hankel matrix using singular value decomposition (SVD). PCA identifies orthogonal directions of maximum variance, revealing dominant low-dimensional structures within the high-dimensional representation~\cite{pearson1901liii}. 
Let $\mathbf{X}\in\mathbb{R}^{n\times m}$ denote the Hankel data matrix in Eq.~\eqref{eqn:hankel}, where each column represents a time-shifted copy of the measured time series, and each row represents a state vector in the reconstructed $m$-dimensional phase space.
The mean-centered matrix is defined as
$\mathbf{B}=\mathbf{X}-\mathbf{\overline{X}}$, where $\mathbf{\overline{X}}$ contains the column-wise means. We then compute the SVD of $\mathbf{B}$:
\begin{equation}
\mathbf{B}=\mathbf{U\Sigma V^*}.
\end{equation}

Here, the columns of $\mathbf V$ define the principal directions in the reconstructed $m$-dimensional phase space, while the projection of the Hankel trajectory onto these directions gives the corresponding PCA scores:
\begin{equation} \label{eqn:pca_transformation}
    \mathbf{BV}=\mathbf{U\Sigma}.
\end{equation}
Thus, each column $\sigma_i\mathbf u_i$ of $\mathbf{U\Sigma}$ describes the temporal evolution of the trajectory along the corresponding principal direction $\mathbf v_i$, while the columns of $\mathbf U$ represent the normalized temporal PCA modes. The diagonal entries $\sigma_i$ of $\mathbf\Sigma$ are the singular values, with $\sigma_i^2$ proportional to the variance captured along each principal direction. Hence, SVD transforms the Hankel trajectory into a coordinate system aligned with its principal directions, while the singular values quantify the relative importance of the corresponding modes.
Applying SVD to a Hankel matrix is closely related to Singular Spectrum Analysis (SSA)~\cite{vautard1992SSA,broomhead1986extracting}, a subspace-based time-series method that uses delay embedding and SVD to extract dominant components. Here, we use this decomposition to identify the dominant dynamical components of the reconstructed phase space and track their evolution as potential early-warning indicators.

\section{Modal energy reorganization and early-warning transition} \label{sec: modal energy} 

\begin{figure}[h!]
\centering
    \includegraphics[width=1 \textwidth ]{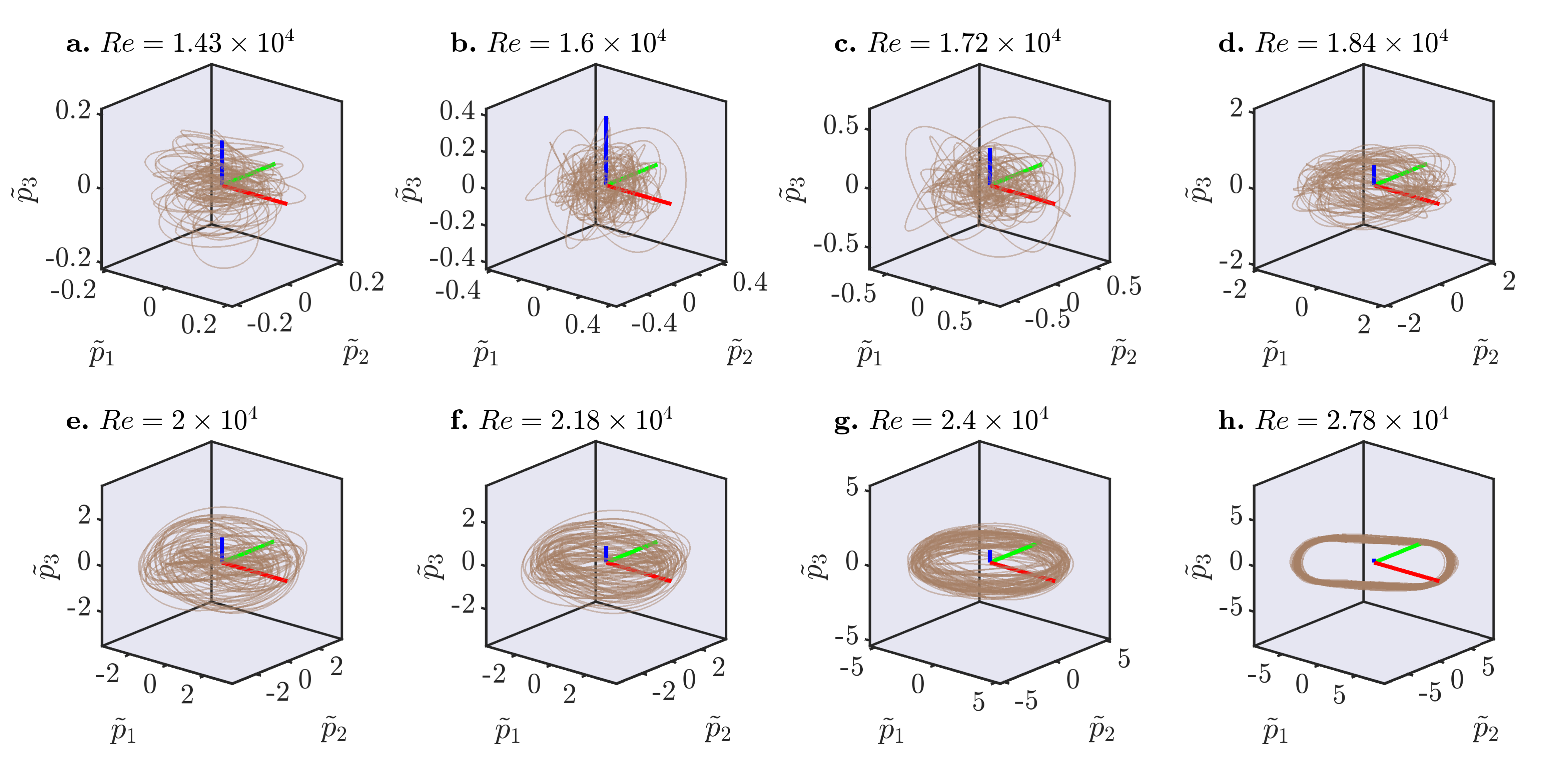}
    \caption{Evolution of the reconstructed phase-space geometry as the system transitions from combustion noise through intermittency to periodic oscillation.}
    \label{fig: fig2_PSR}
\end{figure}

Since SVD is a ranked decomposition based on singular values, we can effectively visualize the three highest-ranked components in a 3D plot, providing insight into the geometry of the reconstructed phase space. As illustrated in Fig.~\ref{fig: fig2_PSR}, the topology of the phase space undergoes significant changes as the Reynolds number $Re$ varies. At low $Re$, in the regime of combustion noise, the phase trajectory is multi-dimensional, with the singular values of the first three components being of the same order of magnitude (as indicated in the plot). As $Re$ increases, the singular values of the first two dimensions increase drastically compared to the third, causing the phase space trajectory to flatten out, eventually forming a two-dimensional ring, which is characteristic of limit cycle oscillations. 
To quantify changes in the reconstructed phase-space geometry, we normalize the singular values such that the 2-norm of the normalized singular-value vector $\boldsymbol{\hat{\sigma}}$ is unity:
\begin{equation} \label{eqn: sigma_normalization}
    \lVert \boldsymbol{\hat{\sigma}} \rVert_2 = 1.
\end{equation}
The squared normalized singular values, $\hat{\sigma}_i^2$, can then be interpreted as the relative energy contained in each PCA mode.

\begin{figure}[h!]
\centering
    \centerline{\includegraphics[width=1 \textwidth ]{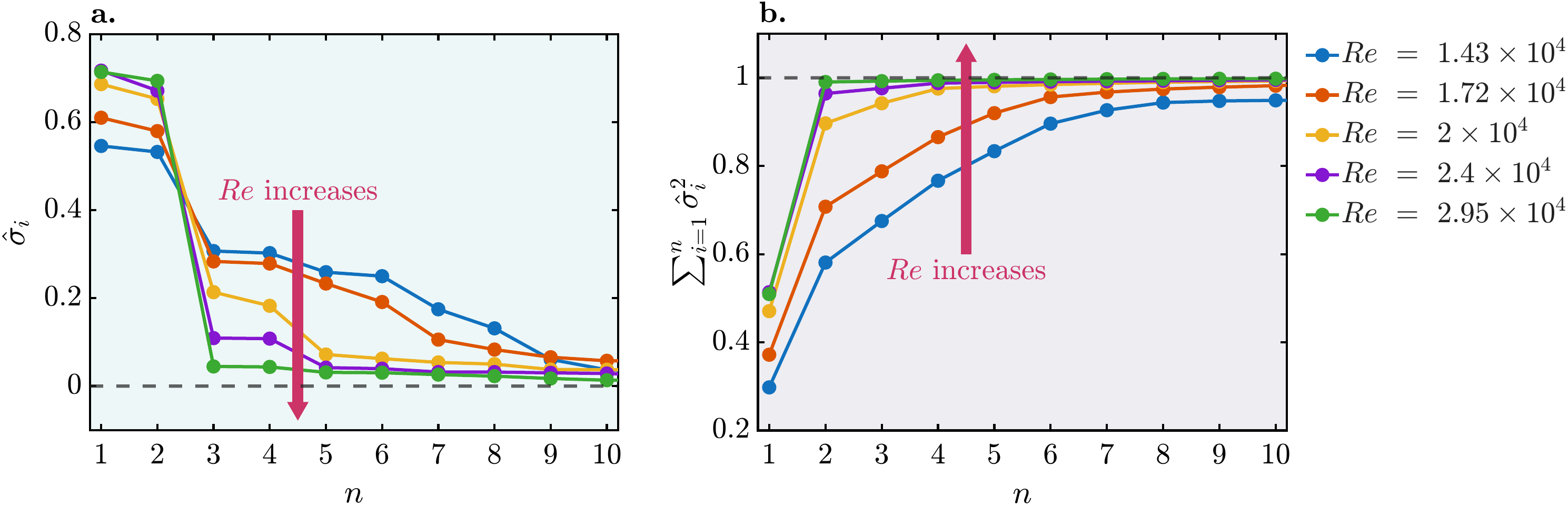}}
    \caption{\textbf{a.} Normalized singular values, \(\hat{\sigma}_i\), of the individual PCA modes. \textbf{b.} Cumulative modal energy, \(\sum_{i=1}^{n}\hat{\sigma}_i^2\), contained in the leading \(n\) PCA modes. Following the normalization in Eq.~\ref{eqn: sigma_normalization}, the total modal energy sums to unity when all \(N\) modes are included.}
    \label{fig:cumsum_sigma_normal}
\end{figure}

In Fig.~\ref{fig:cumsum_sigma_normal}, we show the singular values of individual modes $\hat \sigma_i$ and the cumulative modal energy, $\sum_{i=1}^{n}\hat{\sigma}_i^2$. As shown in Fig.~\ref{fig:cumsum_sigma_normal}(a), as $Re$ increases, the leading modes become increasingly dominant, while the contributions of higher-order modes diminish. 
In Fig.~\ref{fig:cumsum_sigma_normal}(b), since the singular values are normalized according to Eq.~\eqref{eqn: sigma_normalization}, the cumulative energy over all modes equals unity for each operating condition. As $Re$ increases, the modal energy becomes increasingly concentrated in the leading modes, indicating that fewer modes are required to capture the dominant dynamics. This trend suggests a progressive reduction in the effective dimensionality of the system as it approaches thermoacoustic instability. 

\begin{figure}[h!]
\centering
    \includegraphics[width=0.55 \textwidth ]{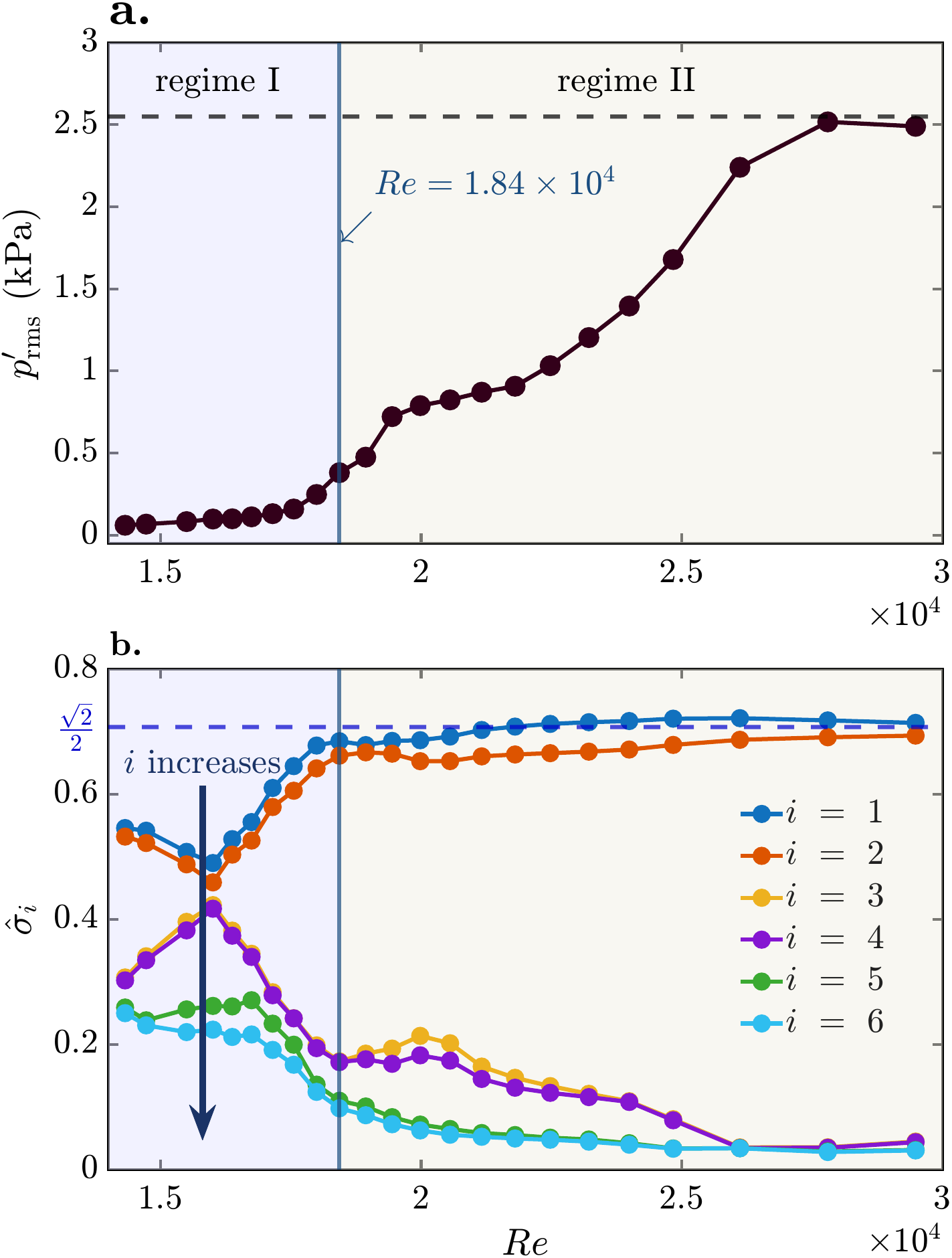}
    \caption{Evolution of the first six normalized singular values as a function of $Re$, compared with $p'_{\mathrm{rms}}$. In Regime I, the leading singular values exhibit non-monotonic variations, indicating a redistribution of modal energy. 
    In Regime II, $\hat{\sigma}_1$ and $\hat{\sigma}_2$ approach and settle around $\sqrt{2}/2$ as the system evolves toward periodic oscillations. 
    More broadly, the leading singular values begin to converge toward their asymptotic values before the rapid growth in $p'_{\mathrm{rms}}$, suggesting that the preceding modal reorganization may provide an early indication of the transition toward periodic oscillations.}
    \label{fig: rms_vs_sigma}
\end{figure}

To further examine how this concentration develops during the transition, we track the normalized singular values $\hat{\sigma}_i$
as a function of $Re$, and compare their evolution with the overall trend of $p'_{\rm rms}$, as shown in Fig.~\ref{fig: rms_vs_sigma}. The transition can be divided into two regimes. 
In Regime I, the singular-value curves exhibit a non-monotonic dip, suggesting an exchange of energetic dominance among the first four modes. 
In Regime II, the leading mode pair, corresponding to modes 1 and 2, becomes dominant as the system approaches the state of periodic oscillation. As shown in Fig.~\ref{fig: fig2_PSR}, this transition is accompanied by a progressive flattening of the reconstructed phase-space trajectory into a nearly two-dimensional ring. In this limit, the contributions from higher-order modes become negligible compared with the first two modes. Since the normalized singular values satisfy $\|\hat{\boldsymbol{\sigma}}\|_2=1$ and the first two modes contain nearly equal energy in the periodic oscillation, $\hat{\sigma}_1$ and $\hat{\sigma}_2$ approach and settle around $\frac{\sqrt{2}}{2}$. 
For comparison, the rms amplitude of the pressure fluctuations, $p'_{\text{rms}}$, is shown in Fig.~\ref{fig: rms_vs_sigma}(a). The onset of Regime II occurs well before the pressure amplitude reaches its fully developed limit-cycle level. This indicates that the reorganization of modal energy precedes the large-amplitude growth of the pressure oscillations, and may therefore serve as an early-warning indicator of the transition to thermoacoustic instability. 

\section{Frequency interpretation of PCA mode pairs} \label{sec: frequency} 
The modal-energy analysis above reveals a non-monotonic dip in Regime I, suggesting an exchange of energetic dominance between the leading mode pairs. 
This observation motivates a closer examination of the physical content of the PCA modes by analyzing the frequency spectra of the left singular vectors in $\mathbf{U}$, since distinct thermoacoustic processes may occupy different frequency bands. 
This can be achieved by applying the discrete Fourier transform to each column of $\mathbf{U}$. 
Let $\mathbf{F}$ denote the unitary DFT matrix,
such that $\mathbf{F}^{*}\mathbf{F}=\mathbf{I}$.
By left-multiplying $\mathbf{B}$ by $\mathbf{F}$, we obtain 
\begin{align*}
    \underbrace{\mathbf{\FT B}}_{\mathbf{B}_F} &=\underbrace{\mathbf{\FT U}}_{\mathbf{U}_F} \mathbf{\Sigma V^*}. \\
\end{align*}
Since the columns of $\mathbf{U}_F$ remain orthonormal, the resulting factorization is a valid singular value decomposition:
\begin{equation}
    \mathbf{B}_F=\mathbf{U}_F \mathbf{\Sigma} \mathbf{V}^*.
    \label{eqn:fourier_pca}
\end{equation}
Notice that the singular values did not change. Hence, the Fourier-transformed modes are still ranked based on the original energy levels. Thus, we may examine the dominant frequencies in each mode and understand how the physics changed from combustion noise to periodic oscillation, allowing us to understand the transfer of energy between different physical phenomena by looking at the frequencies present in each mode.

\begin{figure}[h!]
\centering
    \includegraphics[width=0.9 \textwidth ]{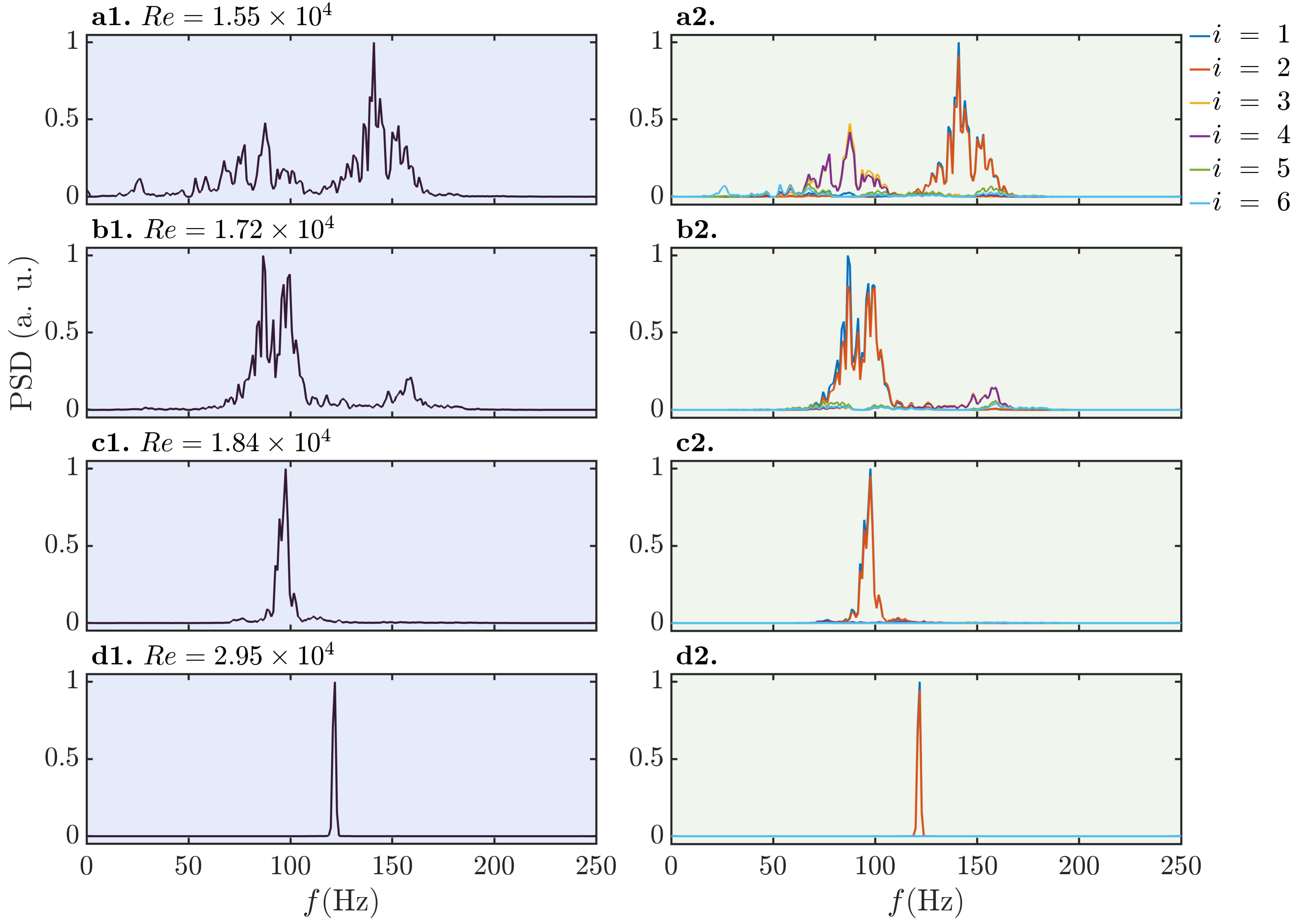}
    \caption{Left: Power spectral density (PSD) of the pressure time series at each $Re$. Right: PSD of the corresponding PCA modes. Modes $2n-1$ and $2n$ exhibit nearly identical frequency content, indicating that the PCA modes naturally occur in pairs.}
    \label{fig:pca_psd}
\end{figure}

Unlike the Fourier transform, which decomposes a signal into frequency components, PCA decomposes the data into orthogonal modes ranked by their energy content. As seen in the PSDs on the left of Fig.~\ref{fig:pca_psd}, distinct frequency bands may correspond to different dynamical components of the system. For example, broadband low-frequency content may be associated with combustion noise, whereas a narrower spectral band may indicate an emerging periodic oscillation. 
The PCA decomposition, as shown on the right of Fig.~\ref{fig:pca_psd}, separates the broadband spectrum into distinct modal components that are easier to interpret. 
In Fig.~\ref{fig:pca_psd}(a1), the original pressure spectrum contains two distinct frequency bands, while the PSDs of the corresponding PCA modes in Fig.~\ref{fig:pca_psd}(a2) isolate these bands into separate modal pairs. 
The frequency decomposition further reveals that the PCA modes naturally organize into pairs.  
Consistent with Fig.~\ref{fig: rms_vs_sigma}, modes $2n-1$ and $2n$ exhibit similar singular values and nearly identical frequency content, suggesting that each pair captures a common oscillatory component. Similar paired decomposition of the dominant frequency bands is observed in Fig.~\ref{fig:pca_psd}(b--d). 
The leading mode pair, $i=1,2$, captures the most energetic frequency band, while $i=3,4$ captures the next most energetic band, and so on. Since the Fourier-transformed modes retain the original singular-value ranking, as shown in Eq. \ref{eqn:fourier_pca}, their frequency content can be used to identify the dominant dynamical components at each operating condition.

As demonstrated by both Fig.~\ref{fig: rms_vs_sigma} and Fig.~\ref{fig:pca_psd}, the modes come in pairs, in terms of energy and frequency content. For an arbitrary matrix $\mathbf{B}$ with rank $m$, SVD gives the low-rank approximation:
\begin{equation}
    \mathbf{B}_r = \sum_{i=1}^r \sigma_i u_i v_i^*, \quad r\leq m. 
\end{equation}
Here, in our thermoacoustic data set, the modes come in pairs. Therefore we can group them to reconstruct the time series corresponding to each pair. Recall that in our Hankel matrix formulation, the first column of $\mathbf{B}$ contains a mean-centered segment of the original time series. For example, grouping modes 3 and 4 yields the following low-rank Hankel matrix and corresponding time series: 
\begin{align}
    \mathbf{B}_{3,4} &= \sum_{i=3}^4 \sigma_i u_i v_i^*, \\
    x_{3,4} &= \mathbf{B}_{3,4} \mathbf{e_1}
\end{align}
where 
\begin{equation*}
\mathbf{e}_1 = [1,0,0, ..., 0]^T 
\end{equation*}
For any mode pair $2n-1$ and $2n$, we can reconstruct the corresponding low-rank phase space and time series. 
\begin{align} 
    \mathbf{B}_{2n-1,2n} &= \sum_{i=2n-1}^{2n} \sigma_i u_i v_i^*, \\
    x_{2n-1,2n} &= \mathbf{B}_{2n-1,2n}\mathbf{e_1}. \label{eqn:lowrank_ts}
\end{align}

\begin{figure}[h!]
\centering
\centerline{\includegraphics[width=0.65 \textwidth]{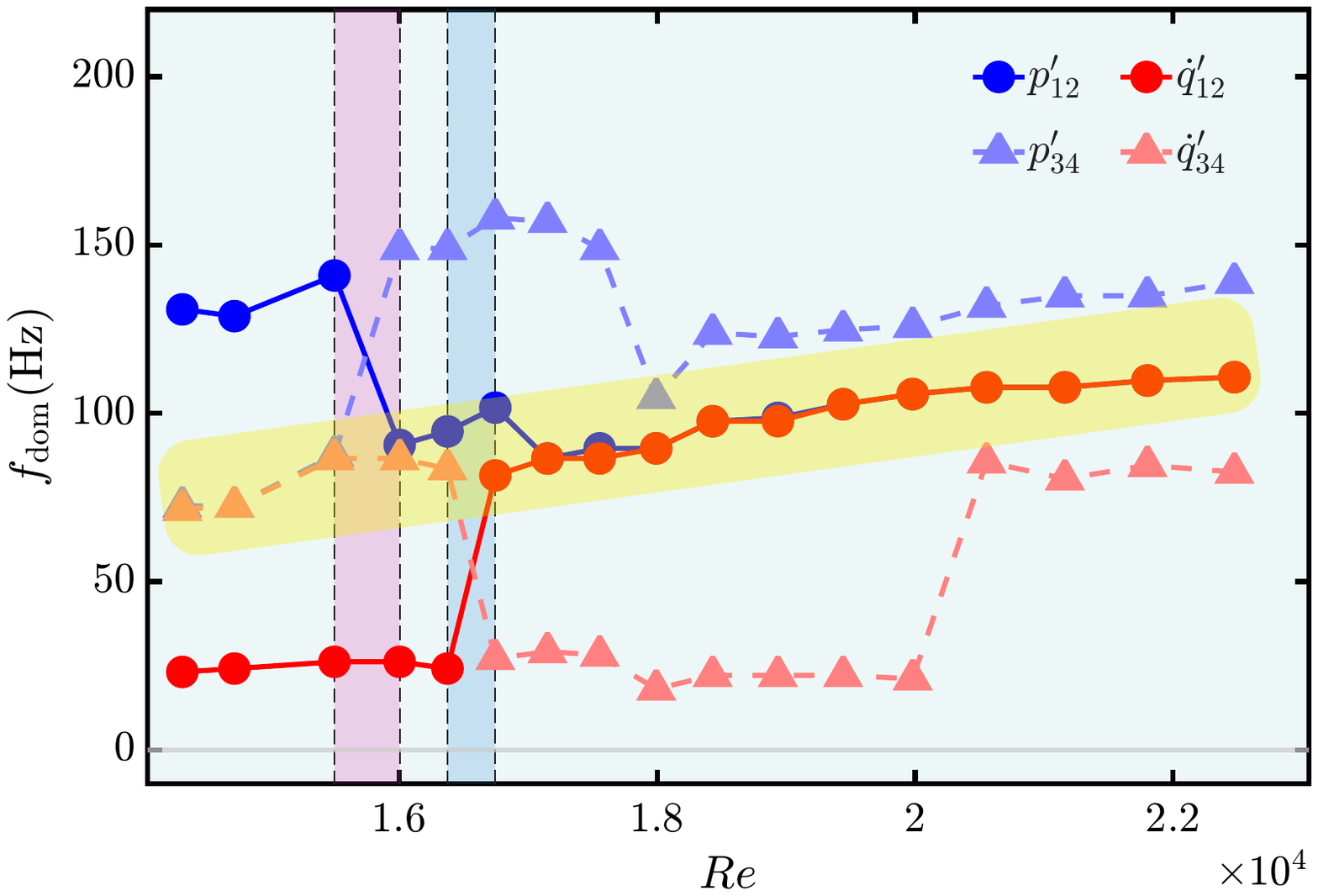}}
\caption{Dominant frequencies of the low-rank signals \(p'_{12}\), \(p'_{34}\), \(\dot{q}'_{12}\), and \(\dot{q}'_{34}\), reconstructed using Eq.~\eqref{eqn:lowrank_ts}. The evolution of these frequencies illustrates the change in modal ranking between the first and second PCA mode pairs during the transition.}
    \label{fig: p vs q freq band}
\end{figure}

Summing all mode contributions recovers the full-order Hankel matrix, so grouping the modes into pairs reorganizes the decomposition without altering the original representation. In the following analysis, we consider only the first six modes (the first three pairs), which contain most of the modal energy. This grouping enables analysis of individual modal components and facilitates interpretation of the dominant dynamical processes. 
As shown in Fig.~\ref{fig: p vs q freq band}, we first extract the dominant frequencies of the low-rank pressure signals \(p'_{12}\) and \(p'_{34}\), reconstructed from modes 1--2 and 3--4, respectively. To investigate how the frequency evolution of individual modal components relates to the overall system dynamics, we apply the same decomposition to the unsteady heat-release-rate signal $\dot q'$, yielding the corresponding low-rank signals $\dot q'_{12}$ and $\dot q'_{34}$.

As discussed in the previous section, a cusp appears in Regime I of the transition (Fig. \ref{fig: rms_vs_sigma}), where the branches corresponding to modes $i=1,2$ and $i=3,4$ nearly intersect. This indicates an exchange in modal ranking, as the frequency component initially associated with modes $i=3,4$ progressively gains energy and becomes dominant. 
This mode switch becomes more evident in Fig.~\ref{fig: p vs q freq band}. During the early stage of the transition, before the cusp, the two dominant frequencies in the pressure signal are the chamber fundamental frequency ($\approx130$ Hz) and a lower-frequency component ($\approx87$ Hz). As the flow rate increases, the crossover occurs at the 4th data point ($Re =1.60 \times10^4 $) in Fig. \ref{fig: p vs q freq band}. Consequently, the $\approx87$ Hz component becomes associated with the higher-ranked mode pair, while the chamber fundamental shifts to the lower-ranked pair. Similarly, a mode switch is also observed between $\dot{q}'_{12}$ and $\dot{q}'_{34}$ at the 6th data point ($Re =1.67 \times10^4$).

\section{Hidden synchronization in low-rank instability modes} \label{sec: low rank and sync}

\begin{figure}[h!]
\centering
\centerline{\includegraphics[width=0.8 \textwidth]{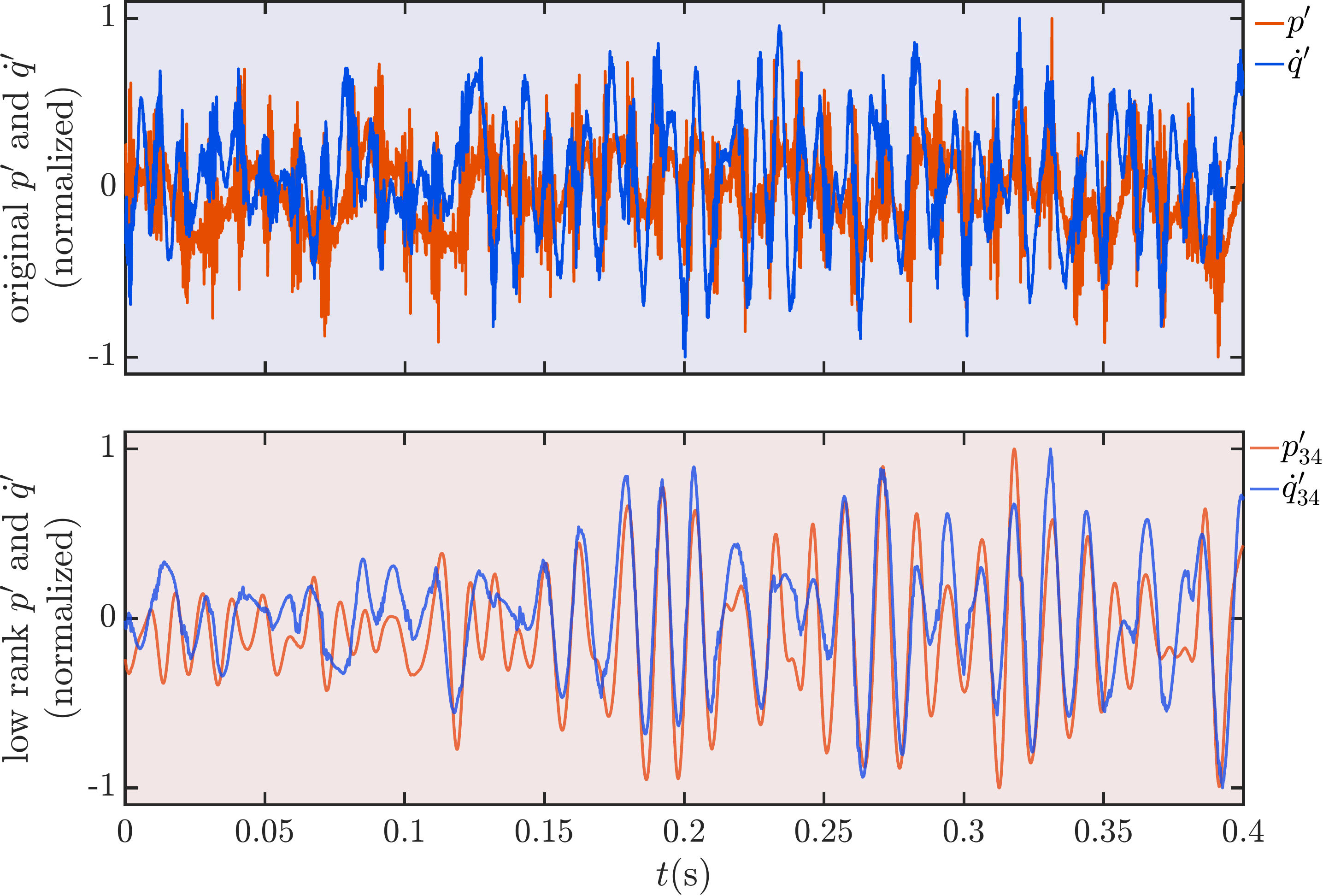}}
    \caption{Comparison of the original $p'$ and $\dot q'$ time series with the corresponding low-rank signals $p'_{34}$ and $\dot q'_{34}$ in the combustion-noise regime ($Re=1.47\times10^4$). The low-rank signals reveal temporally aligned high-amplitude oscillations that are largely obscured in the original time series.}
    \label{fig: low rank vs pq sync}
\end{figure}

As discussed in the previous section, the low-rank time series reconstructed from modes 1--2 and 3--4 of both $p'$ and $\dot q'$ exhibit a mode switch during the transition, indicating a global shift in the dominant frequency content as the system approaches instability. More importantly, a frequency component associated with the eventual periodic oscillation is present in both $p'$ and $\dot q'$ throughout the transition. This component initially appears in $p'_{34}$ and $\dot q'_{34}$, and shifts to $p'_{12}$ and $\dot q'_{12}$ after the mode switch. The persistence of a common frequency in both signals suggests that coupling between pressure and unsteady heat release rate may emerge well before the onset of large-amplitude instability, motivating a closer examination of their synchronization. 
As shown in Fig.~\ref{fig: low rank vs pq sync}, we compare the low-rank signals $p'_{34}$ and $\dot q'_{34}$ at a combustion-noise condition ($Re=1.47\times10^4$) with the corresponding original time series $p'$ and $\dot q'$. The reconstructed signals exhibit clear temporal synchronization during high-amplitude events, whereas this behavior is not readily distinguishable in the original signals. Because the Hankel-PCA decomposition and low-rank reconstruction are applied independently to $p'$ and $\dot q'$, the emergence of similar temporal behavior suggests that the method can reveal hidden synchronization between $p'$ and $\dot q'$ at an early stage of the transition.

Based on these observations, we further quantify the synchronization between the low-rank time series associated with the instability mode using the phase-locking value (PLV). 
PLV provides a statistical measure of phase synchronization between two signals over time~\cite{lachaux1999measuring}. For two signals $x_1(t)$ and $x_2(t)$ with instantaneous phases $\phi_{x_1}(t)$ and $\phi_{x_2}(t)$, the phase difference is defined as
\begin{equation}
    \Delta\phi(t)=\phi_{x_1}(t)-\phi_{x_2}(t).
\end{equation}
The phase-locking value is then given by
\begin{equation}
    \mathrm{PLV}
    =
    \frac{1}{N}
    \left|
    \sum_{n=1}^{N}
    e^{i\Delta\phi(t_n)}
    \right|,
\end{equation}
where $N$ is the number of samples. A PLV close to unity indicates a nearly constant phase difference and therefore strong phase synchronization, whereas lower values indicate weaker phase locking.
As demonstrated in previous work~\cite{pawar2017jfm}, PLV and $\Delta\phi$ exhibit distinct behaviors across different dynamical regimes. In the periodic regime, $p'$ and $\dot q'$ become phase synchronized, with $\Delta\phi$ remaining nearly constant and $\mathrm{PLV}\approx1$. In contrast, during combustion noise, $\Delta\phi$ drifts over time, resulting in a low PLV. Therefore, $\Delta\phi$ and PLV provide useful measures for quantifying synchronization between $p'$ and $\dot q'$.

\begin{figure}[h!]
\centering
\centerline{\includegraphics[width=0.6 \textwidth]{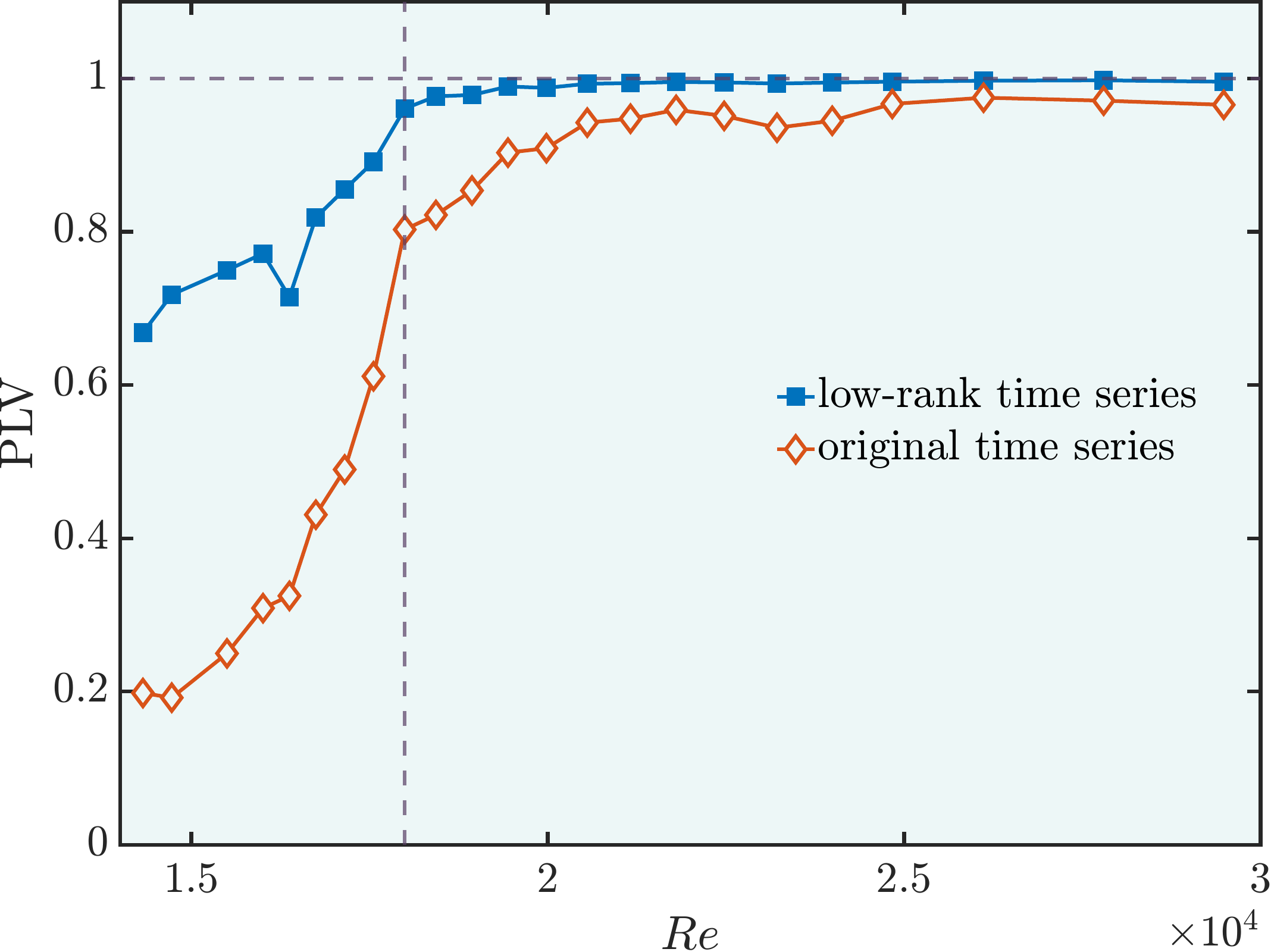}}
    \caption{PLV as a function of $Re$ for the original and low-rank $p'$ and $\dot q'$ signals. The low-rank time series are reconstructed from the PCA mode pair associated with the instability using Eq.~\eqref{eqn:lowrank_ts}. The low-rank signals exhibit elevated PLV at earlier operating conditions, revealing synchronization that is obscured in the original time series.}
    \label{fig:PLV}
\end{figure}

For the synchronization analysis, the low-rank mode pair is selected according to its dominant frequency. Specifically, at each operating condition, we select the mode pair whose dominant frequency lies within the instability-associated frequency band highlighted in Fig.~\ref{fig: p vs q freq band}. 
The evolution of PLV with $Re$ for both the original and low-rank time series is shown in Fig.~\ref{fig:PLV}. The low-rank $p'$ and $\dot q'$ signals associated with the instability mode exhibit substantially higher PLV than the original signals, even within the combustion-noise regime. While synchronization is largely obscured in the original time series at these early operating conditions, the low-rank reconstruction reveals phase coupling and temporal mode synchronization between $p'$ and $\dot q'$ well before the onset of large-amplitude thermoacoustic instability. This hidden synchronization behavior therefore provides an additional early-warning indicator of the impending transition. 

\section{Geometric scaling of phase-space flattening} \label{sec: power law} 

The modal-energy analysis and frequency decomposition above show that the transition to instability is accompanied by both an increasing concentration of energy in the leading PCA modes and a reorganization of the associated frequency content. We next quantify this geometric change directly by introducing a scalar measure of phase-space flattening. This allows the gradual collapse of the reconstructed trajectory toward a nearly two-dimensional limit-cycle structure to be compared across different datasets and operating conditions. 
As shown above, the PCA modes occur in nearly degenerate pairs, with modes 1–2 and 3–4 exhibiting similar energy and frequency content; therefore, we use $\hat \sigma_1$ and $\hat \sigma_3$ to represent the first and second mode pairs, respectively. 
This then allows us to compare across different phase space geometries and define a flatness ratio $\eta$ in the third principal component direction using the normalized singular values $\hat{\sigma}_i$:
\begin{equation} \label{eqn:flatness_eta_def}
    \eta = \frac{\hat{\sigma}_1}{\hat{\sigma}_3}.
\end{equation}
Note that the singular values $\sigma_i$ are ordered in descending order based on the energy of each corresponding principal component. Additionally, as the system approaches thermoacoustic instability, the pressure time series oscillation becomes more periodic, causing the phase space to flatten and become a circle (Fig.~\ref{fig: fig2_PSR}). We will refer to this process as a loss of dimensionality during the route to instability. 
In Fig.~\ref{fig: fig2_PSR}, the green vector corresponds to $\sigma_3$, while the blue and red vectors correspond to $\sigma_1$ and $\sigma_2$, respectively. In the limit of perfect periodic oscillation, the phase space becomes nearly flat with $\hat{\sigma}_1=\hat{\sigma}_2=\frac{\sqrt{2}}{2}$ and 
\begin{equation}
    \lim_{\hat{\sigma}_3 \to 0} \eta = \infty. 
\end{equation}
Having defined the flatness ratio $\eta$, we now examine whether its variation follows a simple scaling relation during the transition. Since the normalized singular values satisfy Eq. \ref{eqn: sigma_normalization}, the relationship between $\eta$ and the residual higher-order modal energy can be derived directly from the singular-value spectrum. This provides a geometric interpretation of the self-organization process: as the system approaches periodic oscillation, the third and higher modes progressively lose relative importance compared with the leading mode pair.
Empirically, we discovered that $\{\hat\sigma_i\}_{i\geq 5}$ contribute negligibly to the singular value spectrum. Starting from the normalization in Eq.~\ref{eq: scaling1}, 
\begin{equation} 
    \hat{\sigma}_1^2+ \hat{\sigma}_2^2+ \hat{\sigma}_3^2+ \hat{\sigma}_4^2+ \sum_{i=5}^N \hat{\sigma}_i^2 =1
    \label{eq: scaling1}
\end{equation}
and using the observed pairing of the PCA modes, $\hat{\sigma}_1 \approx \hat{\sigma}_2$ and $\hat{\sigma}_3 \approx \hat{\sigma}_4$, we obtain 
\begin{equation}
    2\hat{\sigma}_1^2+ 2\hat{\sigma}_3^2+ \sum_{i=5}^N \hat{\sigma}_i^2 =1,
    \label{eq: scaling2}
\end{equation}
dividing by $\hat{\sigma}_3^2$ gives 
\begin{equation} 
    \frac{2\hat{\sigma}_1^2}{\hat{\sigma}_3^2} + 2 + \frac{\sum_{i=5}^N \hat{\sigma}_i^2}{\hat{\sigma}_3^2} = \hat{\sigma}_3^{-2}.
    \label{eq: scaling3}
\end{equation}
Defining the relative residual energy with respect to $\hat\sigma_3^2$ of the higher-order modes as  
\begin{align}
    k=\frac{\sum_{i=5}^N \hat{\sigma}_i^2}{\hat{\sigma}_3^2}
    \label{eq: scaling4}
\end{align}
Using the flatness ratio
$\eta=\hat{\sigma}_1/\hat{\sigma}_3$, Eq.~\ref{eq: scaling3} can be rewritten as:
\begin{align}
    2\eta^2 + 2 + k &= \hat{\sigma}_3^{-2}
\end{align}
Therefore:
\begin{equation} 
    \eta^2 = \frac{1}{2} (\hat{\sigma}_3^{-2}-2-k)
\end{equation}

\begin{figure}[h!]
\centering
    \centerline{\includegraphics[width = 0.9 \textwidth]{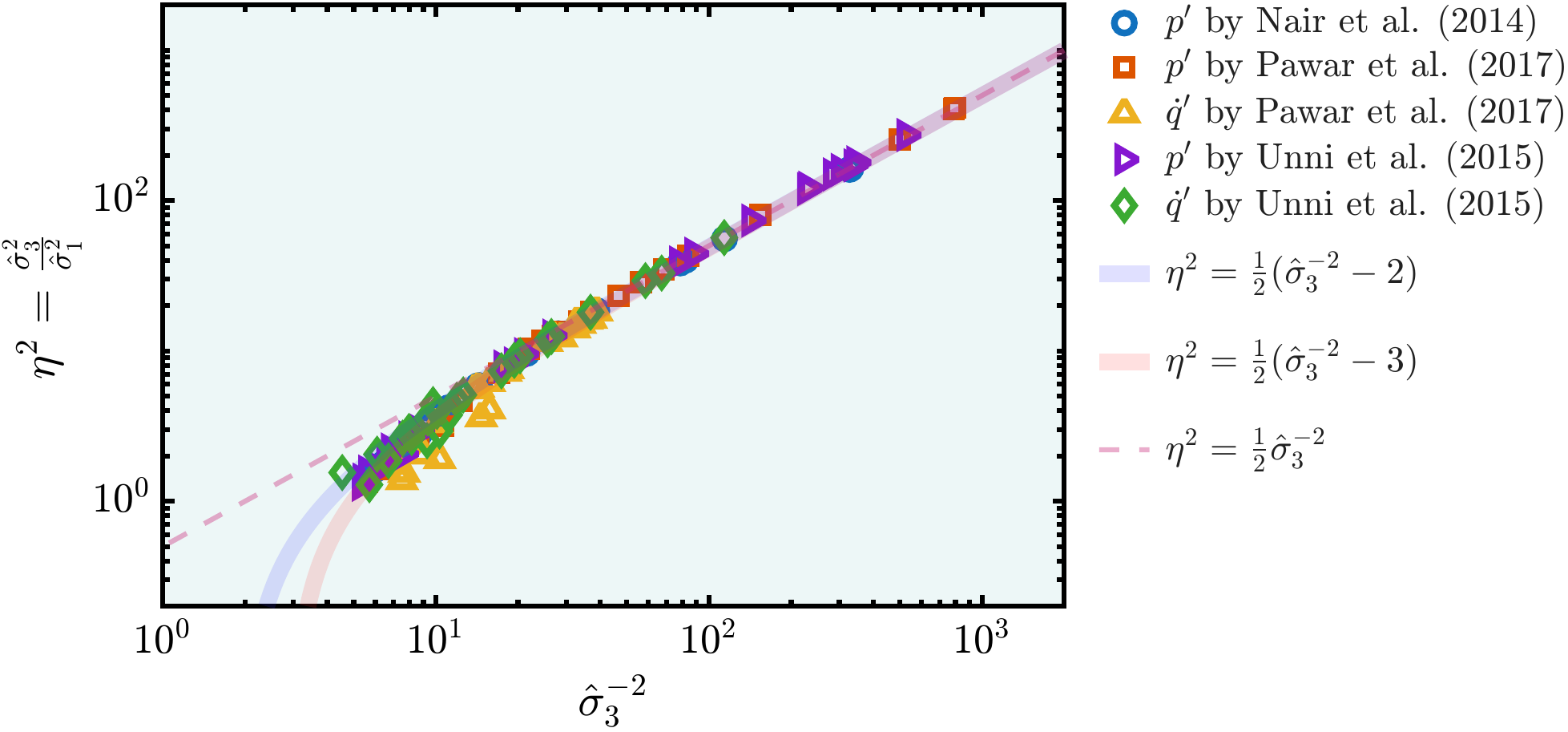}}
    \caption{Scaling relation between $\eta^2$ and $\hat\sigma_3^{-2}$. The $k=0$ and $k=1$ reference curves span a representative range of the observed scaling, together with the asymptotic relation as $\hat\sigma_3\rightarrow0$.}
    \label{fig: power law}
\end{figure}

We next examine the limiting behavior of $k$. First, consider the perfectly periodic regime, where $\hat{\sigma}_1 \approx \hat{\sigma}_2 \approx \frac{\sqrt{2}}{2} \gg \hat{\sigma}_i$ for all $i \geq 3$. 
In the limiting case where modes $i\ge5$ become negligible relative to the second mode pair, $k\to0$. 
At the other extreme, for a high-dimensional system with a sufficiently decaying modal-energy distribution, multiple higher-order modes contribute appreciably relative to the second mode pair, such that $k\sim\mathcal{O}(1)$. 
Note that this estimate does not constitute a general upper bound on $k$; for spectra with weak modal-energy decay, $k$ may exceed unity. 
Thus, $\eta$ depends on the contribution of higher-order modes through $k$. As representative cases, we consider $k=0$ and $k=1$, which yield 
\begin{equation}
    \eta^2 = \frac{1}{2}(\hat{\sigma}_3^{-2}-2),
\end{equation}
and
\begin{equation}
    \eta^2 = \frac{1}{2}(\hat{\sigma}_3^{-2}-3),
\end{equation}
These two curves provide a representative range for the observed scaling. In addition, as $\hat{\sigma}_3 \rightarrow 0$,

$$
\frac{1}{2}\left(\hat{\sigma}_3^{-2}-2\right)\sim \frac{1}{2}\hat{\sigma}_3^{-2}.
$$
These scaling relations are shown in Fig.~\ref{fig: power law}. The experimental data from previous studies by Nair et al. \cite{nair2014jfm_intermittency}, Pawar et al. \cite{pawar2017jfm}, and Unni et al. \cite{unni2015jfm} exhibit good agreement with the derived scaling relations. Overall, the analysis establishes a direct relationship between the geometric evolution of the reconstructed phase space and the redistribution of energy among the PCA modes.

\section{Conclusion} \label{sec: conclusion} 

In this study, we developed a Hankel-PCA framework to characterize the critical transition from combustion noise to thermoacoustic instability using time-series measurements.
We applied Hankel embedding to one-dimensional time-series measurements for phase-space reconstruction and then performed PCA to decompose the reconstructed dynamics into energy-ranked modes. This framework allows us to track the evolution of individual dynamical components as the control parameter changes and the system approaches instability.
The analysis reveals that the transition to instability is accompanied by a systematic reorganization of modal energy. Specifically, energy progressively concentrates in the leading PCA mode pairs, while the contributions of higher-order modes diminish, resulting in a reduction in the effective dimensionality of the system. 

We further observed that this modal reorganization occurs before the oscillation amplitude reaches its large-amplitude state, suggesting that it can serve as a potential early-warning precursor to thermoacoustic instability.
Spectral analysis further shows that the PCA modes naturally appear in pairs associated with distinct frequency bands, allowing us to isolate components directly related to the large-amplitude instability from broadband combustion noise.
The decomposition also enables the reconstruction of low-rank time series from selected mode pairs. Using these reconstructed signals, we identify temporal synchronization between $p'$ and $\dot q'$ components before the system transitions into the instability regime. 

We also quantified changes in the aspect ratio of the reconstructed phase-space trajectories. Across multiple experimental datasets, the resulting relationship between $\eta^2$ and $\hat{\sigma}_3^{-2}$ exhibits a consistent scaling and approaches the derived asymptotic behavior as the system approaches periodic oscillation.

Together, these results demonstrate that the Hankel-PCA framework provides a common modal representation for examining energy redistribution, frequency content, synchronization, and geometric changes during the transition to thermoacoustic instability, providing a basis for developing data-driven early-warning indicators from experimentally measured time series.

\subsection*{\textbf{Acknowledgement}}
This work at UCSD is supported by the US National Science Foundation (Grant number: CBET-2053671). 
The authors are grateful to Dr. Samadhan A. Pawar and Dr. Vineeth Nair for sharing their experimental data for model validation. 
We thank Dr. Induja Pavithran from IIT Madras for useful discussions.
R. I. Sujith is grateful for the financial support of the Science and Engineering Research Board (SERB) of the Department of Science and Technology (DST) through its J. C. Bose Fellowship (JCB/2018/000034/SSC). 

\subsection*{\textbf{Compliance with ethical standards}}
This article does not contain any studies involving animals or human subjects performed by any of the authors.

\subsection*{\textbf{Conflict of interest}}
The authors declare that they have no conflict of interest.

\subsection*{\textbf{Data Availability}}
The datasets generated during the current study are available from the corresponding authors upon reasonable request.

\bibliographystyle{spmpsci_unsrt.bst}
\bibliography{references}
\end{document}